\pdfoutput=1
\RequirePackage{amsmath}
\documentclass[paper]{JFM-FLM_Au}
\usepackage{graphicx}
\usepackage{amsmath,amssymb}
\usepackage{upgreek}
\AtBeginDocument{\renewcommand{\upi}{\uppi}}
\usepackage{natbib}
\usepackage{bm}
\usepackage{booktabs}
\usepackage{xcolor}
\hypersetup{colorlinks=true,linkcolor=blue,citecolor=blue,urlcolor=blue}
\renewcommand{\email}[1]{\href{mailto:#1}{#1}}
\graphicspath{{fig/}}
\providecommand{\Rey}{\mathit{Re}}

\newcommand{\Tlow}{0.46}
\newcommand{\Thigh}{3.5}
\newcommand{\muspan}{4.5}
\newcommand{\ZXa}{1.2}
\newcommand{\ZXb}{1.8}
\newcommand{\Vw}{5.2}
\newcommand{\Vr}{2.0}
\newcommand{\Vt}{1.8}
\newcommand{\Vu}{5.5}
\newcommand{\Vv}{26.3}
\newcommand{\Nw}{2.0}
\newcommand{\Nr}{0.7}
\newcommand{\Nt}{0.6}
\newcommand{\Nu}{1.9}
\newcommand{\Nv}{10.1}
\newcommand{\Ncw}{1.4}
\newcommand{\Ncr}{0.6}
\newcommand{\Nct}{0.5}
\newcommand{\Ncu}{1.9}
\newcommand{\Ncv}{8.5}
\newcommand{\Vkw}{4.6}
\newcommand{\Vkr}{1.7}
\newcommand{\Vkt}{1.6}
\newcommand{\Vku}{4.6}
\newcommand{\Vkv}{22.4}

\newcommand{\Rnw}{3.6}
\newcommand{\Rnrew}{39}

\newcommand{\Rnr}{1.5}
\newcommand{\Rnrer}{36}

\newcommand{\Rnt}{1.2}
\newcommand{\Rnret}{36}

\newcommand{\Ekw}{0.3}
\newcommand{\Nfw}{2.1}
\newcommand{\Nsfw}{0.4}

\newcommand{\Ekr}{0.1}

\newcommand{\Nsbw}{0.7}
\newcommand{\Nsbr}{0.3}
\newcommand{\Nsbt}{0.2}
\newcommand{\Nsbu}{0.6}
\newcommand{\Nsbv}{2.7}

\newcommand{\Gnc}{0.1}

\newcommand{\Cga}{1.3}

\newcommand{\Cgb}{2.1}

\newcommand{\Zhouf}{0.4}

\newcommand{\Pb}{112}

\newcommand{\Pbl}{37}
\newcommand{\Bw}{0.1}
\newcommand{\Br}{0.04}
\newcommand{\Bt}{0.04}
\newcommand{\Bu}{0.09}
\newcommand{\Bv}{0.5}
\newcommand{\Bnw}{2.0}
\newcommand{\Bnr}{0.7}
\newcommand{\Bnt}{0.6}
\newcommand{\Bnu}{1.9}
\newcommand{\Bnv}{9.9}

\newcommand{\Bxw}{0.5}

\newcommand{\Bxr}{0.04}

\newcommand{\Tla}{0.76}
\newcommand{\Mla}{0.82}

\newcommand{\Phw}{4.9}

\newcommand{\Pcw}{1.1}

\newcommand{\Paw}{5.2}

\newcommand{\tcross}{0.46}

\newcommand{\Yl}{11}

\newcommand{\Yls}{5}
\newcommand{\Yk}{1}

\newcommand{\Yks}{4}

\newcommand{\Ymin}{0.124}
\newcommand{\Ygap}{8}

\newcommand{\Yra}{9}
\newcommand{\Yrb}{12}
\newcommand{\Hcc}{5.6}
\newcommand{\Hch}{3.7}
\newcommand{\Hca}{0.4}
\newcommand{\Hlc}{1.2}
\newcommand{\Hlh}{9.9}
\newcommand{\Hla}{11.0}

\newcommand{\Ydefd}{0.001}

\newcommand{\Sky}{1.2}

\newcommand{\Lcc}{13}
\newcommand{\Llc}{8}
\newcommand{\Uch}{5}
\newcommand{\Ulh}{10}
\newcommand{\Rca}{33}
\newcommand{\Rcb}{48}

\newcommand{\Stwl}{39}
\newcommand{\Stwk}{13}

\newcommand{\Stwb}{17}

\newcommand{\Sos}{1.5}
\newcommand{\Soq}{2.8}
\newcommand{\Wpd}{27}
\newcommand{\Wsh}{0.60}
\newcommand{\Wsep}{0.49}
\newcommand{\Wrea}{0.91}
\newcommand{\Wdab}{0.007}
\newcommand{\Wyb}{0.119}
\newcommand{\Wyc}{0.134}
\newcommand{\Wvb}{46}
\newcommand{\Wvc}{36}
\newcommand{\Wpa}{32}
\newcommand{\Wpb}{26}
\newcommand{\Wka}{10}
\newcommand{\Wsk}{0.001}
\newcommand{\Wth}{2.2}
\newcommand{\Wca}{14}
\newcommand{\Wcb}{25}
\newcommand{\Wrt}{31}
\newcommand{\Wxc}{0.90}
\newcommand{\Wxva}{0.91}
\newcommand{\Wxvb}{0.92}
\newcommand{\Wpc}{16}
\newcommand{\Wpn}{7}
\newcommand{\Wsa}{0.68}
\newcommand{\Wsb}{0.73}
\newcommand{\Wrc}{31}
\newcommand{\Wrn}{50}
\newcommand{\Wtw}{2.0}
\newcommand{\Wmw}{1.7}

\newcommand{\Wtk}{10}
\newcommand{\Wld}{4}
\newcommand{\Wkl}{33}
\newcommand{\Wkk}{12}
\newcommand{\Wkc}{11}
\newcommand{\Wop}{1.5}
\newcommand{\Wsl}{4}
\newcommand{\Wtg}{0.8}
\newcommand{\Wtm}{1.0}

\newcommand{\mhot}{1.29}

\newcommand{\Vsa}{3.4}
\newcommand{\Rsa}{2.3}
\newcommand{\Vsb}{7.2}
\newcommand{\Rsb}{5.0}

\newcommand{\Suc}{5.1}

\newcommand{\Slateb}{0.8}
\newcommand{\Searly}{4.5}

\newcommand{\Nthin}{23}
\newcommand{\Ndense}{2}

\newcommand{\Vlw}{4.9}

\newcommand{\Vhw}{6.7}

\newcommand{\Nhw}{2.6}

\newcommand{\Blw}{0.2}
\newcommand{\Blr}{0.1}
\newcommand{\Gtw}{0.2}
\newcommand{\Gncr}{0.02}
\newcommand{\Gtr}{0.07}
\newcommand{\Gnct}{0.02}
\newcommand{\Gtt}{0.06}
\newcommand{\Gncu}{0.08}
\newcommand{\Gtu}{0.2}
\newcommand{\Gncv}{0.2}
\newcommand{\Gtv}{0.8}

\newcommand{\Qva}{2.8}
\newcommand{\Qra}{2.3}
\newcommand{\Qka}{1}
\newcommand{\Qvb}{5.0}
\newcommand{\Qrb}{2.9}
\newcommand{\Qkb}{2.2}
\newcommand{\Qvc}{5.0}
\newcommand{\Qrc}{3.3}
\newcommand{\Qkc}{2.7}
\newcommand{\Qtw}{15}

\newcommand{\Rnu}{4.7}
\newcommand{\Rnreu}{38}
\newcommand{\Rnv}{21.3}
\newcommand{\Rnrev}{35}
\newcommand{\Xla}{2.8}
\newcommand{\Xlb}{3.6}
\newcommand{\Xfa}{1.1}
\newcommand{\Xfb}{1.4}
\newcommand{\Xra}{40}
\newcommand{\Xrb}{70}

\newcommand{\Wrk}{55}

\newcommand{\Wtpl}{10}
\newcommand{\Wufa}{1.23}
\newcommand{\Wufb}{1.10}

\newcommand{\Knsa}{56}

\newcommand{\Knsc}{7}

\title{No effective Reynolds number replaces the viscosity law in the viscous shock tube}
\lefttitle{E. Roohi and S. Stefanov}
\righttitle{Viscosity law and Reynolds number in the viscous shock tube}
\author{Ehsan Roohi\aff{1} \and Stefan Stefanov\aff{2}}
\affiliation{\aff{1}Department of Mechanical and Industrial Engineering, University of Massachusetts Amherst, Amherst, MA 01003, USA
\aff{2}Institute of Mechanics, Bulgarian Academy of Sciences, Sofia, Bulgaria}
\corresau{Ehsan Roohi, \email{roohie@umass.edu}}
\begin{document}
\maketitle

\begin{abstract}
The viscous shock tube is a standard test of Navier--Stokes solvers. \href{https://doi.org/10.1017/jfm.2026.11797}{Zhang \& Xu (\textit{J. Fluid Mech.}, vol. 1038, 2026, A44)}
proposed it for kinetic methods: at Reynolds numbers $\Rey=50$ and $100$ their solutions of Shakhov's relaxation model differ from Navier--Stokes solutions by $1$--$2$\,\% in wall density (kinetic effects).
They assume constant viscosity, but the viscosity of a gas increases with temperature (the viscosity law), and temperature varies more than sevenfold in the tube.
We solve the Navier--Stokes equations, the relaxation model and, for nitrogen, the full Boltzmann equation, whose viscosity follows from the force between molecules.
Constant viscosity predicts a separation that nitrogen does not have: at $\Rey=50$ the gas flowing back along the wall behind the reflected shock separates a second time (onset at $\Rey\approx\Wrc$). In nitrogen this hot gas, more viscous and slower, does so only above $\Rey\approx\Wrn$, with slip above~\Wrk.
No constant viscosity, hence no effective Reynolds number, replaces the viscosity law: the one closest in wall density keeps the second separation, and those without it put the shock's triple point too high.
More viscous cold gas ahead of the shock raises this point, more viscous hot gas behind lowers it; the viscosity law makes only the hot gas more viscous.
At $\Rey=50$ the viscosity law changes wall density and shear stress by \Vw\ and \Stwl\,\% on average; kinetic effects, mostly slip, change them by \Nw\ and \Stwk\,\% and dominate only early.
Tests of kinetic methods should include the viscosity law.

\end{abstract}

\section{Introduction}\label{sec:intro}

A shock wave reflected from the closed end of a tube runs back through the
boundary layer that the incident shock left on the side wall. The layer
separates, the foot of the shock splits at the triple point into the two legs of a $\lambda$, and
vortices form behind the shock \citep{Mark1958,Weber1995}. The hot gas behind the shock is used in chemical kinetics and
hypersonic shock tunnels; cold driver gas can leak into it through the split foot \citep{Davies1969}. \citet{Daru2001,Daru2009} made
this interaction a closed problem, the viscous shock tube, now a standard test of Navier--Stokes solvers with grid-converged
solutions at Reynolds numbers $\Rey$, see (\ref{eq:mu}), of $200$ and $1000$ \citep{Zhou2018}.

\citet{Zhang2026} took the problem down to $\Rey=50$ and $100$. They
solved a kinetic model equation, the relaxation model of \citet{Shakhov1968}, in which a
relaxation term replaces the collision integral of the Boltzmann equation. The gas density along the side wall, in the following called the wall density, differs between this solution and their Navier--Stokes solution by \ZXa\,\% at $\Rey=50$ and
by \ZXb\,\% at $\Rey=100$ (our averages over the curves of their figure 12). They concluded that non-equilibrium effects matter even in this flow, and proposed the tube at low
Reynolds numbers as a test case for kinetic and multiscale methods.

Like \citet{Daru2009} and \citet{Zhou2018}, Zhang \& Xu take the viscosity to be
constant, a natural choice to test numerical schemes. But the temperature in
the tube varies between $\Tlow$ and $\Thigh$ times its initial value, and the
viscosity of nitrogen therefore by a factor of $\muspan$. We call this dependence of the viscosity $\mu$ on the temperature $T$ the viscosity law. It follows from the force between molecules:
a repulsion with an inverse power of the distance gives $\mu\propto T^{\omega}$, with $\omega=1/2$ for hard
spheres and $\omega=1$ for Maxwell
molecules \citep{Bird1994}. No gas has a constant viscosity ($\omega=0$). A relaxation model can
be given one, because its relaxation time is prescribed, but then describes no real gas. The Boltzmann equation cannot: there the force between the molecules fixes the viscosity.

This raises two questions. First, can one constant viscosity, that is one effective Reynolds number, give the flow of a gas, with its separation and its friction at the wall, as the viscosity at a reference temperature
does for a boundary layer \citep{Eckert1956}? Second, how large are kinetic effects, the differences between a kinetic and a Navier--Stokes solution with the same viscosity law, compared with the effect of this law?
We answer both questions for nitrogen, changing one thing at a time. Constant viscosity turns out to predict a separation of the flow that does not occur in nitrogen.
In our survey \citep{Roohi2026} we attributed most of the difference between a coarser Boltzmann solution and the solution of Zhang \& Xu to the viscosity law, but had no Navier--Stokes solution to test this.

\section{Problem and methods}\label{sec:methods}

\subsection{The tube}
The flow is two-dimensional, in a square of side $L$. Lengths are scaled with $L$, the density $\rho$ with a
reference density $\rho_0$, the temperature $T$ with the initial temperature $T_0$, velocities with the speed of sound $c_0$ at $T_0$, the time $t$ with $L/c_0$ and the pressure $p$ with $\rho_0c_0^2$, so
that $p=\rho T/\gamma$, where $\gamma=1.4$ is the ratio of the specific heats. The coordinate $x$ runs along the tube and $y$ across it, from the side wall;
$u$ and $v$ are the velocities in these directions. The gas is at rest at $T=1$ with
$\rho=120$ for $x<1/2$ (driver gas) and $\rho=1.2$ for $x>1/2$ (driven gas). At $t=0$ the diaphragm at
$x=1/2$ is removed. The walls are adiabatic and at rest; by symmetry, only
$0<y<1/2$ is computed. The viscosity, in units of $\rho_0c_0L$, is
\begin{equation}
  \mu=T^{\omega}/\Rey ,\qquad \Rey=\rho_0c_0L/\mu_0 ,
  \label{eq:mu}
\end{equation}
where $\mu_0$ is the viscosity at $T_0$. With $\omega=0$ it is constant, as in
\citet{Zhou2018} and \citet{Zhang2026}; $\omega=0.74$ gives the viscosity of nitrogen \citep{Bird1994}. The effect of the viscosity law is the difference between $\omega=0.74$ and $\omega=0$ at the same $\Rey$. For nitrogen at $300$\,K in a tube with $L=1$\,cm, $\Rey=50$ means a pressure of \Wpd\,Pa in the driven gas. The heat conductivity and the bulk viscosity are
proportional to $\mu$, so that the viscosity law changes all three. The mean free
path is $(\upi\gamma/2)^{1/2}\,T^{\omega-1/2}/(\rho\,\Rey)$; at
$\Rey=50$ it is initially $0.025$ in the driven and $2.5\times10^{-4}$
in the driver gas. The incident shock (Mach number $2.37$)
reaches the end wall, $x=1$, at $t\approx0.2$. We follow the flow up to $t=1$.

\subsection{Equations solved}
(i) \emph{Boltzmann equation for nitrogen.} We use the kinetic equation of
\citet{Wu2015} for a gas with rotational but no vibrational energy (\S\,S1 of the supplementary material). Elastic collisions are described by the full
Boltzmann operator with a kernel that gives
$\mu\propto T^{0.74}$; the exchange between translational and rotational energy
is a relaxation term. With the constants of \citet{Wu2015} for nitrogen the
Prandtl number is $0.715$ and the bulk viscosity $0.594\,\mu$. Molecules that
hit a wall are re-emitted with a Maxwellian distribution at rest, whose
local, instantaneous temperature makes the energy flux into the wall zero.

(ii) \emph{Relaxation model.} This is equation (i) with the full Boltzmann operator
replaced by the relaxation operator of \citet{Shakhov1968}, as in \citet{Zhang2026}; viscosity and heat conductivity are those of (i) to within $0.6\,\%$. Unlike (i), it can have a constant viscosity.

(iii) \emph{Navier--Stokes equations} with $\omega=0.74$ or $0$, the Prandtl
number and the bulk viscosity of (i), and no slip at the walls. (iv) \emph{Navier--Stokes equations with slip}: equations (iii) with
first-order velocity slip and thermal creep,
\begin{equation}
  u_s=\sigma_P\,\frac{\mu\,(2T/\gamma)^{1/2}}{p}\,\frac{\partial u_s}{\partial n}
     +\sigma_T\,\frac{\mu}{\rho}\,\frac{\partial\ln T}{\partial s},
  \label{eq:slip}
\end{equation}
where $u_s$ is the gas velocity at the wall, $s$ the distance along the wall and $n$ that from the wall. The coefficients of velocity slip, $\sigma_P=1.018$, and of thermal creep, $\sigma_T=1.045$, were computed for model (ii) at a
diffusely reflecting wall (\S\,S11). At the wall the heat flux balances the work of the shear stress, so that (iv) needs no temperature-jump condition.

\subsection{Numerical methods and accuracy}\label{sec:num}
The Boltzmann operator is computed with the fast spectral method
\citep{Mouhot2006,Wu2013} on $60^3$ velocities. Transport and collisions are
advanced together by a second-order finite-volume scheme that follows the
characteristics (\S\S\,S2--S6), on $480\times196$ cells, $1/700$ wide near the foot of the shock and $1/1710$ at the side wall (\S\,S7). The
relaxation model is solved with the same scheme on the same cells and, to measure the error, on cells
twice and half as wide.
The Navier--Stokes equations are solved with a fifth-order shock-capturing finite-volume method (\S\,S11) on
$700\times350$ equal cells, at $\Rey=200$ on $1400\times700$. On $350\times175$ cells the viscosity law changes the wall density at $\Rey=50$ by the same \Vw\,\%; we therefore use these cells for other constant
viscosities, for viscosities changed only in the cold or in the hot gas (\S\,\ref{sec:Re}) and for other gases.
Artificial-intelligence (AI) tools were used to develop programs and analyse solutions (see the \hyperlink{ai}{AI statement}).

\emph{Navier--Stokes solver.} It reproduces the exact structure of a steady shock wave (\S\,S11). At $t=1$ its wall density differs on average by \Zhouf\,\% from
twenty grid-converged values of \citet{Zhou2018} at $\Rey=200$ and, with the Prandtl number and the bulk viscosity of \citet{Zhang2026}, by \Cga\ and \Cgb\,\% from
their Navier--Stokes curves at $\Rey=50$ and $100$, which our cells explain only in part (\S\,S11). At $\Rey=50$ halving the
cell width changes the wall density by \Gnc\,\% and the wall shear stress (\S\,S9) by \Wtg\,\%.

\emph{Kinetic solvers.} In both kinetic solutions the cells leave an error of about \Ekw\,\% in the wall density and of \Ekr\,\% in that of the tube (\S\,S9). With cells half as wide the relaxation model gives kinetic effects of \Nfw\ instead of \Nw\,\% of the wall density.

\emph{Triple point.} The shock front has a kink at this point. We fit straight lines to
the first ridge of $\partial\ln p/\partial x$ below and above the kink and use the height at which they cross. Finer cells and other definitions change differences in height by at most \Ydefd\ (\S\,S11).

\begin{figure}
  \centering
  \includegraphics[width=\textwidth]{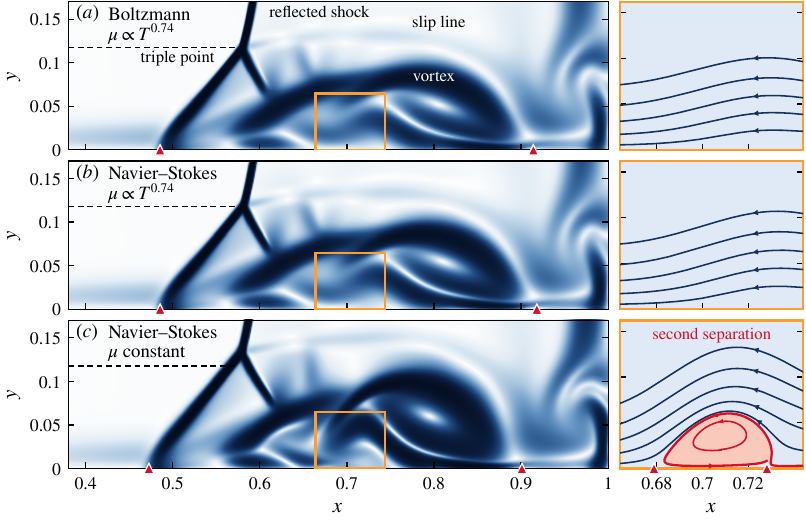}
  \caption{Flow at $\Rey=50$, $t=1$. (\textit{a}) Boltzmann equation and (\textit{b}) Navier--Stokes equations, both with the viscosity of nitrogen; (\textit{c}) Navier--Stokes equations with constant viscosity.
  Left, numerical schlieren, $\exp(-|\nabla\rho|/9\rho)$, dark where the density $\rho$ changes fast; dashed lines, height of the triple point in (\textit{a}). Right, instantaneous streamlines in the orange frames; red, the streamline that leaves the wall and one inside the bubble that it encloses. Triangles, separation and reattachment at the side wall.}
  \label{fig:flow}
\end{figure}

\section{Results}\label{sec:results}

\subsection{The flow at $\Rey=50$}
Figure~\ref{fig:flow}(\textit{a}, left) is a numerical schlieren of the Boltzmann solution for nitrogen at $\Rey=50$, $t=1$ (other times: movie 1, \S\,S10). The shock reflected at $x=1$ has run back to
$x=\Wsh$ through the boundary layer of the side wall. The gas in this layer is hotter than the outer flow, has a lower total pressure and cannot overcome the
pressure rise across the shock \citep{Mark1958}: the flow separates at $x=\Wsep$, the foot of the shock splits into a $\lambda$, and a slip line leaves the triple point. Below this line the separated layer rolls up in a vortex. Between the vortex and the end wall the flow reattaches, at $x=\Wrea$. There the
wall density is highest, \Pb\ against \Pbl\ ahead of the shock, and from there gas flows back along the wall, under the vortex, to the foot of the shock (the reversed flow).

With the viscosity of nitrogen the Navier--Stokes solution (figure~\ref{fig:flow}\textit{b}) almost agrees with the Boltzmann solution: shock, triple point, vortex core and maximum of the wall density lie within \Wdab\ of the same places. With constant viscosity (figure~\ref{fig:flow}\textit{c})
the hot gas along the wall is less viscous than nitrogen and flows back faster (up to \Wufa\ instead of \Wufb); the vortex is larger and stronger (density \Wvc\ instead of \Wvb\ in its core), and the triple point lies higher ($y=\Wyc$ instead of \Wyb).
Between the vortex and the foot of the shock the reversed flow leaves the wall and passes over a bubble of recirculating gas (figure~\ref{fig:flow}\textit{c}, right), which we call the second separation; small vortices beside this flow are known at $\Rey=1000$ \citep{Zhou2018}. Nitrogen has no second separation in either solution (figure~\ref{fig:flow}\textit{a},\textit{b}, right): the wrong viscosity predicts a separation that does not occur.

\subsection{Why no Reynolds number replaces the viscosity law}\label{sec:Re}
\begin{figure}
  \centering
  \includegraphics[width=\textwidth]{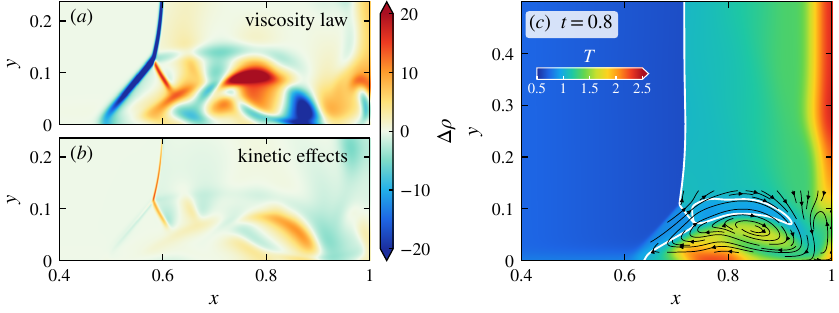}
  \caption{Change $\Delta\rho$ of the density at $\Rey=50$, $t=1$ (\textit{a}) by the viscosity law: Navier--Stokes solution with the viscosity of nitrogen (figure~\ref{fig:flow}\textit{b}) minus that with constant viscosity
  (figure~\ref{fig:flow}\textit{c}); (\textit{b}) by kinetic effects: Boltzmann solution (figure~\ref{fig:flow}\textit{a}) minus Navier--Stokes solution (figure~\ref{fig:flow}\textit{b}), both with the viscosity of nitrogen. The colours end at $\pm20$.
  (\textit{c}) Temperature $T$ and streamlines of the Boltzmann solution at $\Rey=50$, $t=0.8$; white line, $T=1$.}
  \label{fig:two}
\end{figure}

Could another constant viscosity, that is another Reynolds number, give the flow of nitrogen? It would have to change the density as the viscosity law does (figure~\ref{fig:two}\textit{a}): the front leg of the $\lambda$ and the maximum of the wall density move towards
the end wall, the vortex moves down, and the density becomes up to \Wpa\ higher above the vortex core and up to \Wpb\ lower between the vortex and this maximum. On average (table~\ref{tab:diff}) the viscosity law changes the density by \Vw\,\% at the wall and by \Vr\,\% in the tube.

We varied the constant viscosity until the solution came closest to that of nitrogen at $\Rey=50$. This closest constant viscosity depends on the quantity compared: it corresponds to $\Rey=\Rnrew$ for the wall density, to $\Rey=\Wrt$ for the wall shear stress (table~\ref{tab:diff}) and to $\Rey=\Rca$ to \Rcb\ for other quantities and times ($t\geq0.6$).
The first value is near $50/\mhot$, where $\mhot\,\mu_0$ is the mean viscosity of nitrogen next to the wall behind the reflected shock ($y<0.1$, $0.47<t<1$). Even with these viscosities the wall density differs from that of nitrogen by \Rnw\,\% and the wall shear stress by \Stwb\,\%.

\begin{figure}
  \centering
  \includegraphics[width=\textwidth]{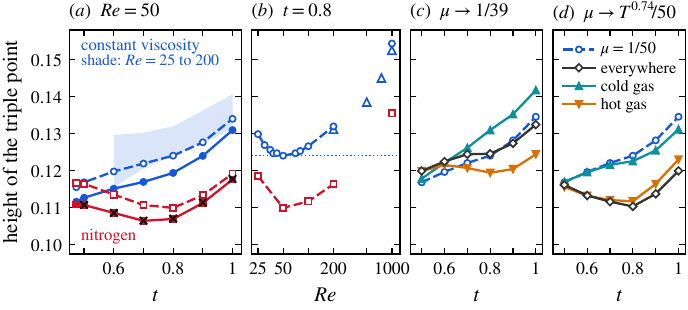}
  \caption{Height of the triple point. (\textit{a}) $\Rey=50$, constant viscosity (blue) and nitrogen (red): Navier--Stokes
  (dashed, open symbols), relaxation model (solid, filled symbols) and Boltzmann equation (crosses); shaded, Navier--Stokes with
  ten constant viscosities, $\Rey=25$ to $200$. (\textit{b}) Navier--Stokes at $t=0.8$ against the Reynolds number ($\Rey=1000$: cells of $1/2800$), constant viscosity (circles; dotted, lowest height; triangles, read from a figure of \citealt{Wissocq2024}) and nitrogen (squares).
  (\textit{c},\textit{d}) Navier--Stokes with $\mu=1/50$ and with this viscosity changed everywhere, only in the cold gas ($T<1$) or only in the hot gas ($T>1$), (\textit{c}) to $1/39$ and (\textit{d}) to that of nitrogen; key for both in (\textit{d}).}
  \label{fig:triple}
\end{figure}

The height of the triple point shows most clearly that no Reynolds number suffices. From $t=0.6$ on the triple point of nitrogen at $\Rey=50$ (figure~\ref{fig:triple}\textit{a}, red) lies below those of all constant viscosities from $\Rey=25$ to $200$ (shaded); from $t=0.7$ on even the lowest of these lies at least \Ygap\,\% higher.
With constant viscosity the height has a minimum as a function of $\Rey$ (figure~\ref{fig:triple}\textit{b}, circles). At $t=0.8$ this minimum is $y=\Ymin$, reached to within $0.001$ for $\Rey\approx\Xra$ to $\Xrb$ (other times: \S\,S11); the height rises towards $\Rey=25$ and towards
$\Rey=1000$ \citep{Wissocq2024}. The triple point of nitrogen (squares) lies below this minimum at all four values of $\Rey$ from $25$ to $200$.

Figure~\ref{fig:two}(\textit{c}) shows the reason: the triple point lies between cold gas ($T<1$) and hot gas ($T>1$). Ahead of the reflected shock all gas is cold, even in the boundary layer: it is driver gas that the expansion wave has cooled. Behind the shock the gas is hot, up to $T=\Wth$ at the side wall, where it flows back to the foot of the shock. The tongue of cold gas above the vortex has passed the two legs of the $\lambda$, which heat the gas less than the single shock above the triple point; with constant viscosity its mass is \Wca\ to \Wcb\,\% larger at $t=1$ (\S\,S10).

We therefore changed the viscosity only in the cold or only in the hot gas (figure~\ref{fig:triple}\textit{c}). Here and in the next paragraph changes are at $t=0.8$, relative to $\mu=1/50$ everywhere. The viscosity of the cold gas sets the thickness of the boundary layer ahead of the shock: with $\mu=1/39$ in the cold gas this layer (up to $0.9$ of the outer speed) is \Lcc\,\% thicker, the reversed flow is unchanged, and the triple point
lies \Hcc\,\% higher. The viscosity of the hot gas sets the speed of the reversed flow: with $\mu=1/39$ in the hot gas the largest speed is \Uch\,\% lower, the boundary layer is unchanged, and the
triple point lies \Hch\,\% lower. With $\mu=1/39$ everywhere these two effects nearly cancel: the triple point rises by \Hca\,\%.

The viscosity law increases the viscosity of the hot gas, not that of the cold gas (figure~\ref{fig:triple}\textit{d}). In the boundary layer ahead of the shock ($T=\Tla$ on average) the viscosity is $\Mla\,\mu_0$, and
the layer is \Llc\,\% thinner. Behind the shock the viscosity next to the wall is $\mhot\,\mu_0$ on average, and the reversed flow is \Ulh\,\% slower. The triple point lies \Hla\,\% lower: \Hlh\,\% if only the hot gas has the viscosity of nitrogen, \Hlc\,\% if only the cold gas has it, which is hardly more than the uncertainty of the height.

The height of the triple point thus depends on two viscosities, of the cold and the hot gas. A lower Reynolds number increases both viscosities, with opposite effects on the height, which cancel at the minimum. The viscosity law increases only the viscosity of the hot gas, which no single constant can do. One constant for the cold and one for the hot gas come closer to nitrogen than the closest single constant (\S\,S11).
The wall density, too, changes mainly through the hot gas: at $t=1$ by \Phw\,\% if only the hot gas has the viscosity of nitrogen, by \Pcw\,\% if only the cold gas has it.
If only the heat conductivity varies with temperature, the triple point lies \Sky\,\% higher at $t=0.8$ (\S\,S11).

\subsection{Separation and friction at the wall: viscosity law against kinetic effects}\label{sec:VN}
For nitrogen kinetic effects change the wall density by
\Bnw\,\%, with the Boltzmann equation as with the relaxation model (table~\ref{tab:diff}): less than the viscosity law (\Vw\,\%), and less than the \Rnw\,\% that remain with the closest constant
viscosity. In the tube (figure~\ref{fig:two}\textit{b}) kinetic effects change the density most between the vortex and the maximum of the wall density, by up to \Wka, a third of the maximum in figure~\ref{fig:two}(\textit{a}); the thin stripe is the shock, shifted by \Wsk.

\begin{figure}
  \centering
  \includegraphics[width=\textwidth]{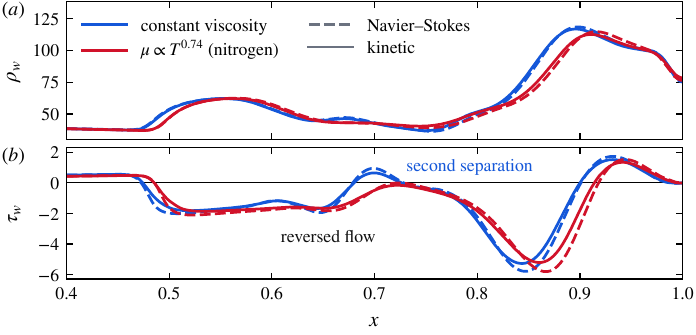}
  \caption{(\textit{a}) Density $\rho_w$ and (\textit{b}) shear stress $\tau_w$ (in units of $\rho_0c_0^2$) at the side wall, $\Rey=50$, $t=1$. Kinetic: relaxation model for constant viscosity, Boltzmann equation for $\mu\propto T^{0.74}$.}
  \label{fig:wall}
\end{figure}

Along the side wall (figure~\ref{fig:wall}) the four solutions pair up by their viscosity, not by the equation solved. The wall density (figure~\ref{fig:wall}\textit{a}) is highest at $x=\Wxc$ with constant viscosity and at $x=\Wxva$ to \Wxvb\ for nitrogen.
The wall shear stress $\tau_w$ (figure~\ref{fig:wall}\textit{b}) changes sign where the flow separates or reattaches. The reversed flow ($\tau_w<0$) runs from the maximum of the wall pressure to the foot of the shock. On its way the wall pressure falls as far as the vortex and rises again beyond it, by \Wpc\,\% with constant viscosity but only by \Wpn\,\% for nitrogen, whose
more viscous hot gas weakens the vortex. With constant viscosity this rise separates the reversed flow from the wall, at $\Wsa<x<\Wsb$. The hot gas decides: with the viscosity of nitrogen only in the hot gas there is no second separation, with this viscosity only in the cold gas there is one.

This second separation is no numerical error: with constant viscosity both the Navier--Stokes equations and the relaxation model predict it, on coarse as on fine cells (\S\,S9). Their agreement hides that nitrogen has none; the Boltzmann equation, whose viscosity cannot be chosen, shows it.
The second separation sets in (figure~\ref{fig:effects}\textit{a}) at $\Rey\approx\Wrc$ with constant viscosity, but for nitrogen only at $\Rey\approx\Wrn$, because the gas at this place is hot ($T=\Wtw$) and its viscosity is $\Wmw\,\mu_0$; slip raises this Reynolds number to about \Wrk\ in the kinetic solutions.
No other constant viscosity helps: the closest one in wall density ($\Rey=\Rnrew$) keeps the second separation, and those without it ($\Rey=25$ and $30$) put the triple point at least \Wtpl\,\% too high for $t\geq0.7$.

\begin{table}
  \centering\setlength{\tabcolsep}{3.3pt}
  \begin{tabular}{llcccccc}
    & solutions & $\rho_w$ & $\tau_w$ & $\rho$ & $T$ & $u$ & $v$\\[3pt]
    Viscosity law, $\omega=0.74$ against $0$ & (iii) & \Vw & \Stwl & \Vr & \Vt & \Vu & \Vv\\
                                             & (ii)  & \Vkw & \Wkl & \Vkr & \Vkt & \Vku & \Vkv\\
    \quad closest constant viscosity (its $\Rey$) & (iii) & \Rnw\ (\Rnrew) & \Stwb\ (\Wrt) & \Rnr\ (\Rnrer) & \Rnt\ (\Rnret) & \Rnu\ (\Rnreu) & \Rnv\ (\Rnrev)\\[3pt]
    Kinetic effects, $\omega=0.74$ & (i), (iii) & \Bnw & \Stwk & \Bnr & \Bnt & \Bnu & \Bnv\\
                                   & (ii), (iii) & \Nw & \Wkk & \Nr & \Nt & \Nu & \Nv\\
    \quad $\omega=0$               & (ii), (iii) & \Ncw & \Wkc & \Ncr & \Nct & \Ncu & \Ncv\\
    \quad not explained by slip, $\omega=0.74$ & (ii), (iv) & $<\Nsbw$ & $<\Wsl$ & $<\Nsbr$ & $<\Nsbt$ & $<\Nsbu$ & $<\Nsbv$\\[3pt]
    Collision operator, $\omega=0.74$ & (i), (ii) & \Bw & \Wop & \Br & \Bt & \Bu & \Bv\\[3pt]
    Cells, half as wide against those used & (iii) & \Gnc & \Wtg & \Gncr & \Gnct & \Gncu & \Gncv\\
                                             & (ii)  & \Gtw & \Wtm & \Gtr & \Gtt & \Gtu & \Gtv
  \end{tabular}
  \caption{Mean differences in per cent between two solutions $a$ and $b$, $\Rey=50$, $t=1$: density $\rho_w$ ($\overline{|a/b-1|}$) and shear stress $\tau_w$ ($\overline{|a-b|}/\overline{|b|}$) at the side wall, $0.39<x<1$; density $\rho$, temperature $T$ and velocities $u$, $v$ in the tube ($\overline{|a-b|}/\overline{|b|}$).
  Solutions: (i) Boltzmann equation, (ii) relaxation model, (iii) Navier--Stokes equations,
  (iv) Navier--Stokes equations with slip. The closest constant viscosity is compared with nitrogen at $\Rey=50$. Entries with $<$: differences with cells half as wide in (ii), plus the errors that the cells leave in both solutions.}
  \label{tab:diff}
\end{table}

On average $\tau_w$ changes by \Stwl\,\% through the viscosity law and by \Stwk\,\% through kinetic effects. Kinetic effects lower the largest $|\tau_w|$ by \Wtk\,\%; the viscosity law hardly changes this maximum.
The largest pressure and the highest temperature at the side wall change by less than \Wld\,\% through either effect. With constant viscosity, for which the mean free path of the hot gas is shorter, kinetic effects are smaller, \Ncw\ instead of \Nw\,\% of the wall density; \citet{Zhang2026} found \ZXa\,\%, but differently distributed along the wall (\S\,S11).

Kinetic effects dominate early, the viscosity law late (figure~\ref{fig:effects}\textit{b}). The early kinetic effects
are large only in low-density gas (wall density below $12$), whose mean free path is long. At $t=0.2$ the local Knudsen number, the mean free path divided by the shortest length over which density, temperature or velocity change (\S\,S10), exceeds $0.05$, a common limit of the Navier--Stokes equations, along \Knsa\,\% of the side wall, and kinetic effects change the wall density by \Nthin\,\% in the low-density gas and by
\Ndense\,\% elsewhere. By $t=0.4$ hardly any low-density gas is left at the wall, and from $t\approx\tcross$ on the viscosity law has the larger effect. Both effects also lower the triple
point of nitrogen (figure~\ref{fig:triple}\textit{a}): kinetic effects, as \citet{Zhang2026} found, by \Yks\,\% at $t=0.6$ and by about \Yk\,\% at $t=1$, the viscosity law by \Yls\ and \Yl\,\%.

\subsection{Where the kinetic effects come from}
\begin{figure}
  \centering
  \includegraphics[width=\textwidth]{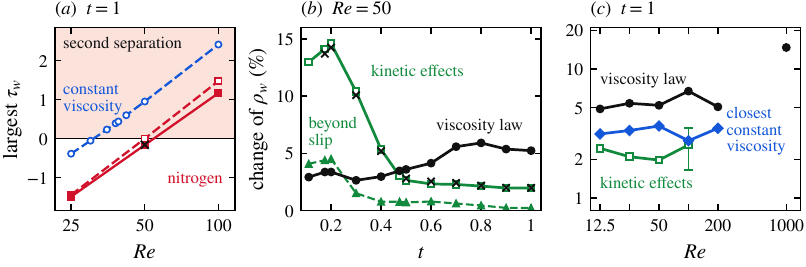}
  \caption{(\textit{a}) Largest wall shear stress $\tau_w$ between the vortex and the foot of the shock at $t=1$; where it is positive (shaded), the reversed flow separates. Dashed, Navier--Stokes; solid, relaxation model; cross, Boltzmann equation.
  (\textit{b},\textit{c}) Mean change of the wall density $\rho_w$ by the viscosity law (circles) and
  by kinetic effects (squares, relaxation model; crosses, Boltzmann equation): (\textit{b}) against time at $\Rey=50$, with the kinetic effects
  that slip does not explain (beyond slip, triangles); (\textit{c}) against the Reynolds number at $t=1$, with the difference that remains with the closest constant viscosity (diamonds); bar, error of the cells.}
  \label{fig:effects}
\end{figure}

At $t=1$ the local Knudsen number exceeds $0.05$ only in the reflected shock and along \Knsc\,\% of the side wall (\S\,S10); farther than $0.02$ from the shocks the shear stress and the heat flux of the Boltzmann solution follow Newton's and Fourier's laws within \Sos\ and \Soq\,\% on average. Most of the kinetic effects are due to slip at the walls, which \citet{Zeitoun2006} included in Navier--Stokes solutions of micro shock tubes.
With the slip condition (\ref{eq:slip}) the Navier--Stokes solution differs from that of the relaxation model, computed on cells half as wide, by \Nsfw\ instead of \Nfw\,\% in the wall density and by less than \Wsl\ instead of \Wkk\,\% in $\tau_w$. The kinetic effects not explained by slip (figure~\ref{fig:effects}\textit{b}, triangles) are
\Searly\,\% of the wall density at $t=0.2$ and at most \Slateb\,\% from
$t=0.4$ on.

The collision operator matters least: with the full Boltzmann operator instead of the relaxation model the
density changes by \Bw\,\% at the wall and by \Br\,\% in the tube (from $t=0.175$ on by at most \Bxw\ and \Bxr\,\%).

\subsection{Other Reynolds numbers, pressure ratios and gases}
At $t=1$ the viscosity law changes the wall density by \Vlw\ to \Vhw\,\% for $\Rey=12.5$ to $200$ and by about \Qtw\,\% at $\Rey=1000$ (figure~\ref{fig:effects}\textit{c}; \S\,S12). With the closest constant viscosity, \Xfa\ to $\Xfb\,\mu_0$, a difference of \Xla\ to \Xlb\,\% remains up to $\Rey=200$ (\S\,S11). Kinetic
effects (relaxation model, up to $\Rey=100$) change the wall density by \Nw\ to \Nhw\,\%; up to $\Rey=50$ less than $1\,\%$ is not explained by slip.
Even at $\Rey=12.5$ the full Boltzmann operator instead of the relaxation model changes the density by less than \Blw\,\% at the wall
and \Blr\,\% in the tube (\S\,S9).
The viscosity law lowers the triple point at $t=0.8$ by \Yra\ to \Yrb\,\% for $\Rey=25$ to $200$ and at $\Rey=1000$ (figure~\ref{fig:triple}\textit{b}). At $\Rey=1000$, however, the triple point of nitrogen lies above the minimum for constant viscosity, and at $t=1$ the viscosity law no longer lowers it.

At initial driver-to-driven pressure ratios of $10$, $30$ and $300$ instead of $100$ the viscosity law changes the wall density at $\Rey=50$ by \Qva, \Qvb\ and \Qvc\,\%; \Qra, \Qrb\ and \Qrc\,\% remain with the
closest constant viscosity; kinetic effects are ${<}\,\Qka$, \Qkb\ and \Qkc\,\%. The wall shear stress gives the same ranking; at the ratio $30$ nitrogen, too, separates a second time (\S\,S12).

For hard spheres and Maxwell molecules ($\omega=0.5$ and $1$) the viscosity law changes the wall density at $\Rey=50$ by \Vsa\ and \Vsb\,\%, almost in
proportion to $\omega$; \Rsa\ and \Rsb\,\% remain with the closest constant viscosity. Sutherland's formula for nitrogen at $T_0=300$\,K, $\mu\propto T^{3/2}/(T+0.37)$, gives \Suc\ instead of \Paw\,\% and a weak second separation, near its onset.

\section{Conclusions}
For nitrogen at $\Rey=25$ to $200$ no effective Reynolds number replaces the viscosity law in the viscous shock tube, and a wrong viscosity can predict a separation that does not occur. With constant viscosity the reversed flow separates a second time from $\Rey\approx\Wrc$ on. In nitrogen ($\mu\propto T^{0.74}$) the hot gas at the wall is more viscous and flows back more slowly, and the second separation sets in only at $\Rey\approx\Wrn$, with slip at about \Wrk.
At $\Rey=50$ neither the agreement between the Navier--Stokes and the kinetic solution with constant viscosity, nor finer cells, nor the best fit of the wall density reveals this error: the constant viscosity closest in wall density keeps the second separation, and those without it put the triple point too high. Its height depends on two viscosities, which one constant cannot match: more viscous cold gas ahead of the shock raises it, more viscous hot gas behind lowers it.

For a prediction the viscosity law comes first. At $\Rey=50$, $t=1$ constant viscosity lets more cold gas pass the foot of the shock; the wall density differs from that of nitrogen by \Vw\,\% on average and the wall shear stress by \Stwl\,\%, with the closest constant viscosity by \Rnw\ and \Stwb\,\%.
Slip at the walls comes second: it causes most of the kinetic effects, \Nw\,\% of wall density and \Stwk\,\% of wall shear stress. The collision operator comes last (\Bw\,\% of the wall density). At $t=1$ the viscosity law has a larger effect than all kinetic effects from $\Rey=12.5$ to $100$ and at pressure ratios from $10$ to $300$.
At $\Rey=50$ the Navier--Stokes equations with the viscosity law and slip suffice from $t=0.4$ on: the wall density differs from the kinetic one by less than $1\,\%$ and, at $t=1$, the wall shear stress by less than \Wsl\,\%. Only earlier, while low-density gas covers part of the wall, is a kinetic solution needed.

For tests of kinetic methods we suggest the viscosity law of a gas instead of the constant viscosity of \citet{Zhang2026}: kinetic effects are then larger, and solutions of the Boltzmann equation, whose viscosity is never constant, can serve as a reference.

\begin{bmhead}[Acknowledgements.]
E.R. thanks Dr Georgia Stuart (Unity Research Computing, University of Massachusetts Amherst) for help in setting up access to Unity and AICR (see Funding), and
OpenAI for three ChatGPT Pro seats for the research group (ChatGPT for Academic Researchers program).
\end{bmhead}

\begin{bmhead}[AI statement.]
\raisebox{1.2\baselineskip}[0pt][0pt]{\hypertarget{ai}{}}Claude (Anthropic; Claude Opus 5.6 and Opus 5.5, \url{https://claude.ai}, December 2026) was used to write, test and run the programs, to analyse the solutions, to write the
scripts that plot the figures from them, and to draft and edit the text; Claude Fable 5.2 was used to review drafts. The authors directed and checked this work and take full responsibility for the paper.
\end{bmhead}

\begin{bmhead}[Funding.]
E.R. acknowledges computing time from the Unity Research Computing Platform, a multi-institutional cluster led by the University of Massachusetts and the
University of Rhode Island; the Artificial Intelligence Computing Resource (AICR) of the Massachusetts Green High Performance Computing Center, with support from the
Commonwealth of Massachusetts and the AICR participating institutions; the National Artificial Intelligence Research Resource (NAIRR) Pilot and the Texas
Advanced Computing Center at The University of Texas at Austin (Vista, allocation NAIRR260731); and the Advanced Cyberinfrastructure Coordination Ecosystem:
Services \& Support (ACCESS) program (allocation MCH260238), which is supported by U.S. National Science Foundation grants 2138259, 2138286, 2138307, 2137603 and
2138296. S.S. was partially supported by the Centre of Excellence in Informatics and Information and Communication Technologies (grant
BG16RFPR002-1.014-0018-C01), financed by the Research, Innovation and Digitalization for Smart Transformation Programme 2021--2027 and co-financed by the European
Union.
\end{bmhead}

\begin{bmhead}[Competing interests.]
The authors declare none.
\end{bmhead}

\begin{bmhead}[Data availability statement.]
The Boltzmann solution at $\Rey=50$ is openly available for $t=0.2$, $0.4$, $0.6$, $0.8$ and $1$ at \url{https://ehsan-roohi.github.io/Boltzmann-SI/benchmark/shock-tube/}; the other solutions
and the scripts are available from the corresponding author upon reasonable request.
\end{bmhead}

\begin{bmhead}[Author contributions.]
E.R.: conceptualization, methodology, software, investigation, visualization, writing (original draft). S.S.: conceptualization, methodology, writing (review and editing).
\end{bmhead}

\bibliographystyle{jfm}
\bibliography{refs}
\end{document}